\documentclass[runningheads]{llncs}
\usepackage[T1]{fontenc}
\usepackage{graphicx}
\usepackage{xcolor}
\usepackage{tikz}
\usepackage[normalem]{ulem}
\usetikzlibrary{positioning,arrows.meta,fit,backgrounds}
\usepackage{listings}
\usepackage[hidelinks]{hyperref}
\usepackage{orcidlink}
\renewcommand{\orcidID}[1]{\,\orcidlink{#1}}
\usepackage{xspace}
\AtBeginDocument{}
\newif\ifshownotes   
\shownotesfalse     

\newcommand{\verify}[1]{\ifshownotes\textcolor{orange}{[CHECK: #1]}\fi}

\newcommand{\eb}[1]{\ifshownotes\textcolor{red}{[EB: #1]}\fi}
\newcommand{\esbmcpython}{\textit{ESBMC-Python}\xspace}

\begin{document}

\title{ESBMC v8.7: Choosing a Type Encoding per Value for Bounded Model Checking of Python\texorpdfstring{\\}{ }(Competition Contribution)}
\titlerunning{ESBMC v8.7 (Competition Contribution)}
\author{Weiqi Wang\inst{1}\orcidID{0009-0005-8247-5994} \and Bruno Farias\inst{1}\orcidID{0009-0002-5124-8607} \and Rafael S\'{a} Menezes\inst{1}\orcidID{0000-0002-6102-4343} \and Xianzhiyu Li\inst{1}\thanks{Jury member}\orcidID{0009-0003-7712-380X} \and Fernanda Alice Duarte\inst{2}\orcidID{0009-0002-0470-7938} \and Rosiane de Freitas\inst{2} \and Sergillam B. Oliveira\inst{2,3} \and Eddie B. de Lima Filho\inst{2,3}\orcidID{0000-0002-2758-4638} \and Lucas C. Cordeiro\inst{1,2}\orcidID{0000-0002-6235-4272}}
\authorrunning{W. Wang et al.}
\institute{University of Manchester, Manchester, UK\\\email{lucas.cordeiro@manchester.ac.uk} \and Federal University of Amazonas, Manaus, Brazil \and TPV Technology, Manaus, Brazil \verify{affiliations, full names and ORCID iDs of the UFAM authors, ORCID iDs of S.~B.~Oliveira and E.~B.~de~Lima~Filho, and the author order}\eb{My info is ok. My orcid is 0000-0002-2758-4638}}

\maketitle

\begin{abstract}
\sloppy

\esbmcpython verifies Python programs by translating them into the GOTO language of the software model checker ESBMC. The central difficulty is that a Python name can hold values of different types, while a bit-precise encoding gives each variable one type. \esbmcpython therefore chooses, for each value, how it is represented in the formulae. Where it is safe, it duplicates code so that each copy has fixed types, and a list statically proved to hold only integers becomes a typed array. A runtime type tag remains only where neither applies, and an unsupported operation on a tagged value becomes a check that fails only on paths that reach it. A reported violation must first be confirmed by concrete execution in CPython or by re-solving with unbounded integers. In its first participation in the Python category, \esbmcpython scored $2364$ points with no incorrect results, ranking third of four verifiers in the overall category.
\end{abstract}

\section{Verification Approach}\label{sec:approach}

\esbmcpython~\cite{DBLP:conf/issta/0001MFSC24} parses a program with CPython, infers its types, and converts it into ESBMC's GOTO intermediate representation (IR)~\cite{cordeiro2011smt,DBLP:conf/kbse/GadelhaMMC0N18,DBLP:conf/tacas/WuLMMGXTPC25}. Symbolic execution and a satisfiability modulo theories (SMT) solver, here Bitwuzla~\cite{DBLP:conf/cav/NiemetzP23}, decide the result, while \textit{k}-induction handles loops~\cite{DBLP:journals/sttt/GadelhaIC17}.

\paragraph{One name, several types.}
In Python, a name can hold values of different types, depending on the branch taken, the arguments of a call, or the elements put into a container. The IR, however, gives each variable one type.
\esbmcpython therefore chooses an encoding per value, trying the three below in order.

\paragraph{Specialization.}
Where the function a call reaches or the type of an argument depends on the path, code is duplicated so that each copy has fixed types.
For instance, if \texttt{f} returns an \texttt{int} and \texttt{g} a \texttt{str}, specialization turns the module-level code on the left of Listing~\ref{lst:dispatch} into that on the right. A rewrite is skipped whenever reflection, such as \texttt{type}, \texttt{getattr}, or f-strings, could reveal the respective copy.
 \eb{Be careful to avoid unusual statements. Here, I prefer to use and refer to a listing, avoiding elements that are not bounded or referenceable.}

\begin{lstlisting}[caption={Dispatch on a function value, before (left) and after (right) specialization.},label=lst:dispatch,captionpos=b,abovecaptionskip=2pt]
h = f if c else g        h = 0 if c else 1
x = h()                  if h == 0: x1 = f(); y1 = x1 * 2
y = x * 2                else:      x2 = g(); y2 = x2 * 2
\end{lstlisting}

\paragraph{Typed lists.}
A typed list is a list whose elements are all integers, or all Booleans held as $0$ or $1$.
Dictionaries and counters whose keys and values are integers reuse it, storing keys and values in turn.
A static analysis in the preprocessor proves this by tracking each list through assignments, returns, and calls, and any list it cannot classify keeps the general encoding.
In the SMT formula, a typed list becomes an array of 64-bit bit-vectors, so loop invariants over it stay in the theories of arrays and bit-vectors.

\paragraph{Type tags.}
Otherwise, the value carries a type identifier, its type tag, next to its payload, and every use branches on the tag.
After \texttt{x = 4 if c else "a"}, for example, \texttt{x * 2} yields \texttt{8} or \texttt{"aa"} depending on the tag of \texttt{x}.
An operation that some of the tagged types do not support becomes a guard, a claim that fails only on paths that reach it.
If no encoding applies, \esbmcpython rejects the program and reports the source position.

\paragraph{Unbounded integers.}
Python integers are unbounded, but the encoding uses 64-bit bit-vectors, so a counterexample may rely on an overflow that Python cannot have.
\esbmcpython therefore confirms each violation before reporting it.
It first replays the counterexample's inputs in CPython, accepting the violation if the replay raises an exception that the property covers.
Failing that, it solves the program again with Z3~\cite{de2008z3} and mathematical integers, accepting the violation if that run repeats it and reporting unknown otherwise.

\paragraph{Properties.}
Each property states that no exception of one family escapes: assertion, arithmetic, data lookup, or dynamic typing errors.
Other exceptions end their path unreported, and assertions become assumptions unless the family is \texttt{AssertionError}.

\section{Software Architecture}

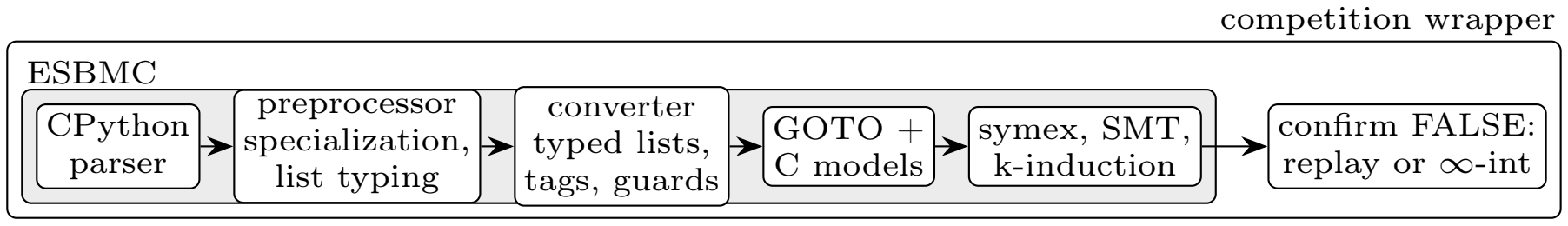
\begin{figure}[t]
\centering
\begin{tikzpicture}[node distance=2.5mm,
  box/.style={draw,rounded corners=2pt,align=center,font=\scriptsize,minimum height=6mm,inner sep=2pt,fill=white},
  arr/.style={-{Stealth[length=2mm]}}]
\node[box] (parse) {CPython\\parser};
\node[box,right=of parse] (pre) {preprocessor\\specialization,\\list typing};
\node[box,right=of pre] (conv) {converter\\typed lists,\\tags, guards};
\node[box,right=of conv] (goto) {GOTO +\\C models};
\node[box,right=of goto] (smt) {symex, SMT,\\k-induction};
\node[box,right=5mm of smt] (conf) {confirm FALSE:\\replay or $\infty$-int};
\draw[arr] (parse) -- (pre); \draw[arr] (pre) -- (conv); \draw[arr] (conv) -- (goto); \draw[arr] (goto) -- (smt); \draw[arr] (smt) -- (conf);
\begin{scope}[on background layer]
\node[draw,rounded corners=2pt,fill=gray!15,fit=(parse)(smt),inner sep=3pt,label={[name=el,font=\scriptsize,anchor=south west,inner sep=1pt]north west:ESBMC}] (esbmc) {};
\node[draw,rounded corners=2pt,fit=(esbmc)(el)(conf),inner sep=3pt,label={[font=\scriptsize,anchor=south east,inner sep=1pt]north east:competition wrapper}] {};
\end{scope}
\end{tikzpicture}
\caption{The pipeline of \esbmcpython. The preprocessor and the converter apply the encodings.}
\label{fig:arch}
\end{figure}

As shown in Fig.~\ref{fig:arch}, the preprocessor runs in CPython and rewrites the syntax tree before conversion, performing specialization and the check to admit a typed list.
Type annotation and conversion are C++ components of ESBMC and emit the typed lists, tags, and guards, while Python's types are modeled in C and compiled into GOTO.
The competition wrapper is a Python script that runs ESBMC once per property and performs the check of Sect.~\ref{sec:approach}.

\section{Strengths and Weaknesses}

In its first year in the Python category, ESBMC scored $2364$ points with no incorrect results, and ranked third of four verifiers, overall and in each sub-category.\footnote{\url{https://sv-comp.sosy-lab.org/2027/results/results-verified/}}
The numbers below come from the official results and log files.

\paragraph{Strengths.}
\esbmcpython is strongest at finding violations.
It reported $196$ correct violations, second only to the winner's $249$ and more than the other two verifiers together.

Once \esbmcpython handles a program, it usually decides every property of it.
For nine in ten programs checked against all four properties, it solved either all four or none, whereas the two abstract interpreters, PyLiSA and MOPSA, succeed or fail per property.
Its relative strength therefore lies where they are weakest.
On assertion safety, it solved almost twice as many tasks as either of them, while on arithmetic, which they prove more easily, it solved the fewest of the four.

All $1436$ results it reported were correct.
The confirmation step withheld $44$ violations that it could not reproduce in CPython or with unbounded integers, and all but three of them were on tasks whose expected verdict is TRUE.
On the real-world programs from Boto3, Chromium Dashboard, and vLLM, \esbmcpython solved all but four of the $408$ tasks.

\paragraph{Weaknesses.}
Of the $536$ tasks \esbmcpython left unsolved, more than half were rejected during conversion and about a third ran out of memory or time.

Loop-heavy programs run into the resource limits.
The QuixBugs tasks for arithmetic and dynamic typing all expect TRUE.
\esbmcpython solved $38$ of these $84$ tasks, while PyLiSA proved all but six.
Of the Semantics tasks it missed, most ran out of memory and the rest out of time.

About two thirds of the rejections come from two dynamic features that the frontend does not encode.
One is a value whose type depends on the path or the caller, such as a dynamically typed variable passed to a function or a method called on a value whose class is not known statically.
The other is a function or method used as a value, including decorators.
Rejections dominate the Pyperformance tasks, where \esbmcpython was the only verifier of the four to solve none, and $70$ of the $88$ tasks were rejected.
Specialization works only on module-level code, so a function value or method receiver inside a function body is still tagged or rejected when its type depends on the path.

Since only violations are confirmed, the $64$-bit encoding can also hide a real violation: for an unbounded \texttt{nondet\_int} value $x$, the competition version reports TRUE for $x \le 2^{63}-1$, which $x = 2^{63}$ violates, although no official result was affected.

\section{Tool Setup and Configuration}

\esbmcpython is part of ESBMC, which enters all its categories with one archive holding the \texttt{esbmc} binary and \texttt{esbmc-wrapper.py}.
It requires CPython~3 on PATH to parse a program and replay counterexamples, provided as version 3.14 by the competition's Ubuntu 26.04 container.
The benchmarking tool runs the wrapper with the property file, the task, and \texttt{-s kinduction}, as specified by the fm-tools entry.
For a Python property, the wrapper writes no witness, since the category has no witness format yet, and calls ESBMC as below, where \texttt{FAMILY} lists the property's exceptions:

\begin{lstlisting}[language={}]
esbmc --sv-comp <task> --k-induction --max-inductive-step 3
      --k-step 2 --unlimited-k-steps --python-check-exceptions FAMILY
\end{lstlisting}

\section{Software Project and Contributors}

ESBMC is developed openly at \url{https://github.com/esbmc/esbmc}, led by the University of Manchester. It was forked from CBMC~v2.9 in 2008, and today about $3$\% of its $361\,000$ lines of C/C++ code still match CBMC's 2011 code. Code inherited from CBMC remains under the BSD 4-clause license, and the rest is under Apache 2.0.
We also contributed $104$ tasks to the category, $102$ from real-world projects and a pair modeled on a CVE.

\begin{credits}
\subsubsection{\ackname} This work was partially funded by the Engineering and Physical Sciences Research Council (EPSRC) grants EP/T026995/1, EP/V000497/1 and EP/X037290/1, and by the Soteria project, awarded by UK Research and Innovation under the Digital Security by Design (DSbD) Programme.

\subsubsection{\discintname} The authors have no competing interests to declare that are relevant to the content of this article.
\end{credits}

\section*{Data-Availability Statement}
The version of \esbmcpython that participated in SV-COMP 2027 is archived at Zenodo, \url{https://doi.org/10.5281/zenodo.24325401}.
It was built from commit \texttt{dc68c7e1f4} of \url{https://github.com/esbmc/esbmc}, 53 commits before the v8.7 release.

\section*{AI-Use Statement}
Generative AI (Claude, Anthropic) assisted in developing parts of the \esbmcpython frontend, in analyzing the official results in Sect.~3, and in editing this paper. The authors reviewed all code, data, and text, and take full responsibility for them.
\verify{confirm the wording of the AI-use statement, which the 2027 call makes mandatory}

\bibliographystyle{splncs04}
\bibliography{refs}
\end{document}